%% file: main.tex
\documentclass[runningheads]{llncs}

\usepackage[T1]{fontenc}
\usepackage{amsmath,amssymb}
\usepackage{graphicx}
\usepackage{booktabs}
\usepackage{array}
\usepackage{placeins}
\usepackage{xcolor}
\usepackage{hyperref}

\newcommand{\F}{\mathbb{F}_2}
\newcommand{\Z}{\mathbb{Z}}
\newcommand{\mm}{\langle 3,3,3\rangle}
\newcommand{\lb}{\operatorname{lb}}
\newcommand{\cp}{\operatorname{cap}}
\newcommand{\sortdesc}{\operatorname{sortDesc}}
\DeclareUrlCommand\lean{}

\begin{document}

\title{Optimal \texorpdfstring{$3\times 3$}{3x3} Matrix Multiplication over \texorpdfstring{$\mathbb{Z}$}{Z}}

\author{Tejasvi Singh Tomar\inst{1}\orcidID{0000-0003-4668-3639} \and
Louis-Martin Rousseau\inst{2}\orcidID{0000-0001-6949-6014} \and
Isaac Rudich\inst{2,3}\orcidID{0000-0002-3106-1020}}
\authorrunning{T. S. Tomar, L.-M. Rousseau, and I. Rudich}
\institute{Google \and
Polytechnique Montréal, Quebec, Canada \and
Carnegie Mellon University, Pittsburgh PA, USA}

\maketitle

\begin{abstract}
We prove that the rank of $3\times 3$ matrix multiplication over $\mathbb{F}_2$, and hence over $\mathbb{Z}$, is exactly 23, showing that Laderman's algorithm is optimal.
The proof builds on Wang's substitution method, which reduces the problem to bounding the rank of 496 classes of subspaces, 469 of which we determine exactly.
We design a custom solver inspired by dynamic programming and constraint programming techniques, then use it as the foundation for the automated design of search procedures and Lean certificates for these classes.
Arguments that constrain the first factors of any hypothetical rank-22 decomposition reduce the solution space enough to admit exhaustive search, which finds none.
The proof is formalized in Lean with a human-designed audit surface of approximately 1,000 lines; everything beyond it is checked mechanically by Lean and need not be read.
Among the algorithms with 23 multiplications, the fewest nonzero coefficients is 139, over $\mathbb{F}_2$ and over $\mathbb{Z}$. Over $\mathbb{F}_2$ the optimum is unique up to symmetry.
A computer search shows that with shared sums, every such algorithm over $\mathbb{F}_2$ or $\mathbb{Z}$ needs at least 50 additions; the best known uses 55.
\end{abstract}

\input{sections/introduction} 
\input{sections/background}   
\input{sections/symmetry}    
\input{sections/compression} 
\input{sections/tomar}       
\input{sections/weight}      
\input{sections/conclusion}

\begin{credits}
\subsubsection{Use of AI tools.}
We used AI as described in the paper, as a tool for generating constraints, for automating the Lean formalization, and to copy edit the paper.
The authors take full responsibility for the content.
\end{credits}

\bibliographystyle{splncs04}
\bibliography{references}


\end{document}

%% file: sections/introduction.tex
\section{Introduction}\label{sec:intro}

Multiplying two $n\times n$ matrices the naive way takes $n^3$ multiplications of numbers.
Strassen showed that two $2\times 2$ matrices can be multiplied with 7 multiplications instead of 8 (Figure~\ref{fig:strassen}) \cite{strassen1969gaussian}.
His algorithm can be applied recursively: an $n\times n$ matrix is split into four $\tfrac n2\times\tfrac n2$ blocks, and each block is treated as one entry of a $2\times 2$ matrix.
This takes $O(n^{\log_2 7})$ multiplications, where $\log_2 7\approx 2.807$, and Strassen's algorithm was proven optimal for $2\times 2$ matrices in 1971 \cite{hopcroft1971minimizing,winograd1971multiplication}.

The same idea works for any fixed size.
An algorithm that multiplies two $3\times 3$ matrices with $r$ multiplications, and works on blocks, multiplies two $n\times n$ matrices with $O(n^{\log_3 r})$ multiplications.
So a $3\times 3$ algorithm improves on Strassen's exponent exactly when $r\le 21$ ($\log_3 21\approx 2.771$), and is worse when $r\ge 22$ ($\log_3 22\approx 2.814$) \cite{blaser2013fast}.
In 1976, Laderman gave a $3\times 3$ algorithm with 23 multiplications ($\log_3 23\approx 2.854$) that works on blocks \cite{laderman1976noncommutative}, and no algorithm with fewer multiplications has been found.

Most lower bounds on the number of multiplications are proven for a restricted class of algorithms, called \emph{bilinear algorithms}.
A bilinear algorithm computes a list of products, each a linear combination of entries of the first matrix times a linear combination of entries of the second.
It then computes each entry of the output as a linear combination of those products.
Matrix multiplication can be written as a tensor, and a bilinear algorithm is equivalent to a \emph{decomposition} of that tensor into a sum of terms, one for each product.
The fewest products a bilinear algorithm needs for a problem is the \emph{rank} of the problem.
Strassen's and Laderman's algorithms are both bilinear, so the rank of $3\times 3$ matrix multiplication is at most 23.
Rank can depend on which numbers appear as coefficients of the linear combinations.
For example, the coefficients may be restricted to $\F$, the field whose only elements are 0 and 1, and in which $1+1=0$.
We write $\mm$ for $3\times 3$ matrix multiplication, and $R_{\F}(\mm)$ and $R_{\Z}(\mm)$ for its rank with coefficients in $\F$ and in $\Z$.

\begin{figure}[!ht]
\small
\hspace*{\fill}%
\begin{tabular}[t]{@{}c@{\;}c@{\;}r@{\;}c@{\;}l@{}}
\toprule
\multicolumn{5}{c}{Products}\\
\midrule
$M_1$ & $=$ & $(A_{11}+A_{22})$ & $\times$ & $(B_{11}+B_{22})$\\
$M_2$ & $=$ & $(A_{21}+A_{22})$ & $\times$ & $B_{11}$\\
$M_3$ & $=$ & $A_{11}$ & $\times$ & $(B_{12}-B_{22})$\\
$M_4$ & $=$ & $A_{22}$ & $\times$ & $(B_{21}-B_{11})$\\
$M_5$ & $=$ & $(A_{11}+A_{12})$ & $\times$ & $B_{22}$\\
$M_6$ & $=$ & $(A_{21}-A_{11})$ & $\times$ & $(B_{11}+B_{12})$\\
$M_7$ & $=$ & $(A_{12}-A_{22})$ & $\times$ & $(B_{21}+B_{22})$\\
\bottomrule
\end{tabular}%
\hspace*{\fill}%
\begin{tabular}[t]{@{}c@{\;}c@{\;}l@{}}
\toprule
\multicolumn{3}{c}{Entries}\\
\midrule
$C_{11}$ & $=$ & $M_1+M_4-M_5+M_7$\\
$C_{12}$ & $=$ & $M_3+M_5$\\
$C_{21}$ & $=$ & $M_2+M_4$\\
$C_{22}$ & $=$ & $M_1-M_2+M_3+M_6$\\
\bottomrule
\end{tabular}%
\hspace*{\fill}
\caption{Strassen's algorithm, which multiplies two $2\times 2$ matrices $A$ and $B$ with 7 multiplications instead of 8.
$A_{ij}$, $B_{ij}$ and $C_{ij}$ are the entries of $A$, $B$ and $C=AB$.}
\label{fig:strassen}
\end{figure}

In 2003, Bläser proved that the rank of $3\times 3$ matrix multiplication is at least 19 \cite{blaser2003complexity,blaser2013fast}.
In March 2026, Wang built on the \emph{substitution method} \cite{pan1966methods,landsberg2017abelian,hopcroft1969minimizing} and raised this to 20 over $\F$, with an automated proof that was independently verified \cite{wang2026automated,beuchert2026independent}.
He sorted every way of imposing certain conditions on $3\times 3$ matrix multiplication into 496 classes, a list we call \emph{Wang's table}, and bounded the rank of each class.
Within ten days of each other in September 2026, Wang \cite{Wan26b} and Yang et al.\ \cite{Yan26} independently proved a lower bound of 21 over $\F$, and Yang et al.\ formalized their proof in Lean, a program that checks mathematical proofs \cite{dMU21}.
In the same month we proved 22 \cite{RR26}, and in the next month we proved 23 \cite{Tom26}; both proofs are in Lean, and this paper presents them and their methods.

Wang's table is over $\F$, so these lower bounds are over $\F$.
Laderman's algorithm also works over $\F$, so $R_{\F}(\mm)=23$.
By Hopcroft and Kerr, a lower bound over $\F$ also holds for algorithms with integer coefficients that work on blocks \cite{hopcroft1969minimizing,hopcroft1973duality,amitsur1950minimal}.
So $R_{\Z}(\mm)=23$ as well, which proves that Laderman's algorithm is optimal: no $3\times 3$ algorithm of this kind can do better than $O(n^{\log_3 23})$.

Rank is not the only measure of an algorithm.
The \emph{weight} of a decomposition is its number of nonzero coefficients.
We prove that the minimum weight of a decomposition with 23 products is 139, over $\F$ and over $\Z$, and that up to symmetry the only optimum over $\F$ is a 23-product algorithm found by Smirnov in 2013 \cite{smirnov2013bilinear} (Section~\ref{sec:weight}).

\paragraph{Contributions.}
All of the following have been formalized in Lean, unless otherwise stated.
The Lean proofs do not depend on compiled code, only on the Lean kernel.
Rudich and Rousseau \cite{RR26}:
(1) designed an exact solver for decompositions that breaks every weight-preserving symmetry of the problem (Section~\ref{sec:symmetry});
(2) designed two strategies for directing AI agents to generate compact Lean proofs of the entries of Wang's table, which gave the rank of 359 of the 496 classes, bounds for the other 137, and the lower bound 22 (Section~\ref{sec:compression});
and (3) designed an easy-to-audit Lean library of approximately 1,000 lines that defines algorithms for matrix multiplication, defines Wang's table, and connects the table to statements about algorithms, so the proof can be verified by reading only those lines.
Tomar \cite{Tom26,Tom26lean}:
(1) built on the proof of the lower bound 22 to prove $R_{\F}(\mm)=23$;
(2) divided that proof into two searches: the first lists, up to symmetry, every way that 22 products could combine the entries of the first matrix, and the second tries to complete each of these to a decomposition;
(3) proved the constraints that make the first search small: raised lower bounds for 111 classes of Wang's table and further limits on these combinations, each proved for every decomposition with 22 products;
(4) required every search to emit certificates that are checked in Lean, so the proof does not trust the search programs;
and (5) ran the work with AI agents, giving each a measurable target and letting cheap measurements decide which ideas to build (Section~\ref{sec:t23}).
Together:
We proved the weight result above, and give a computational proof that a 23-product algorithm that can reuse sums needs at least 50 additions.

%% file: sections/background.tex
\section{Background}\label{sec:background}

\subsection{Decompositions}\label{sec:decompositions}

Number the entries of the $3\times 3$ matrices $A$, $B$ and $C=AB$ from 1 to 9, row by row, and let $T$ be the $9\times 9\times 9$ tensor with $T_{ijk}=1$ when the product of entry $i$ of $A$ and entry $j$ of $B$ appears in entry $k$ of $C$, and $T_{ijk}=0$ otherwise.
A bilinear algorithm with $r$ products is given by a decomposition of $T$ into three $9\times r$ matrices $U$, $V$ and $W$, and we call $r$ the \emph{length} of the decomposition.
Figure~\ref{fig:strassen_uvw} uses Strassen's algorithm as an example to explain how a decomposition is interpreted. 
The algorithm is correct exactly when
\[ T_{ijk}=\sum_{\ell=1}^{r}U_{i\ell}V_{j\ell}W_{k\ell}\quad\text{for all }i,j,k. \]

\begin{figure}[!ht]
\scriptsize
\setlength{\tabcolsep}{1.2pt}
\newlength{\uvwcol}\settowidth{\uvwcol}{$-1$}%
\hspace*{\fill}%
\begin{tabular}[t]{@{}l*{7}{w{r}{\uvwcol}}@{}}
\toprule
$U$ & 1 & 2 & 3 & 4 & 5 & 6 & 7\\
\midrule
$A_{11}$ & 1 & 0 & 1 & 0 & 1 & $-1$ & 0\\
$A_{12}$ & 0 & 0 & 0 & 0 & 1 & 0 & 1\\
$A_{21}$ & 0 & 1 & 0 & 0 & 0 & 1 & 0\\
$A_{22}$ & 1 & 1 & 0 & 1 & 0 & 0 & $-1$\\
\bottomrule
\end{tabular}%
\hspace*{\fill}%
\begin{tabular}[t]{@{}l*{7}{w{r}{\uvwcol}}@{}}
\toprule
$V$ & 1 & 2 & 3 & 4 & 5 & 6 & 7\\
\midrule
$B_{11}$ & 1 & 1 & 0 & $-1$ & 0 & 1 & 0\\
$B_{12}$ & 0 & 0 & 1 & 0 & 0 & 1 & 0\\
$B_{21}$ & 0 & 0 & 0 & 1 & 0 & 0 & 1\\
$B_{22}$ & 1 & 0 & $-1$ & 0 & 1 & 0 & 1\\
\bottomrule
\end{tabular}%
\hspace*{\fill}%
\begin{tabular}[t]{@{}l*{7}{w{r}{\uvwcol}}@{}}
\toprule
$W$ & 1 & 2 & 3 & 4 & 5 & 6 & 7\\
\midrule
$C_{11}$ & 1 & 0 & 0 & 1 & $-1$ & 0 & 1\\
$C_{12}$ & 0 & 0 & 1 & 0 & 1 & 0 & 0\\
$C_{21}$ & 0 & 1 & 0 & 1 & 0 & 0 & 0\\
$C_{22}$ & 1 & $-1$ & 1 & 0 & 0 & 1 & 0\\
\bottomrule
\end{tabular}%
\hspace*{\fill}
\caption{Strassen's algorithm as a decomposition into $U$, $V$ and $W$.
Column $\ell$ of each matrix belongs to product $M_\ell$ of Figure~\ref{fig:strassen}.
For example, column 1 says that $M_1=(A_{11}+A_{22})\times(B_{11}+B_{22})$ and that $M_1$ appears with coefficient 1 in $C_{11}$ and $C_{22}$.}
\label{fig:strassen_uvw}
\end{figure}

Rank is the shortest length of a decomposition, so a decomposition of length $r$ is a certificate that the rank is at most $r$.
Deza et al.\ search for decompositions with constraint programming \cite{deza2023fast}, and Heule et al.\ with a SAT solver \cite{heule2021new}.
A lower bound is much harder.
Computational searches for lower bounds make the question a finite search problem by restricting the entries of $U$, $V$ and $W$ to a finite field.
However, searching directly is intractable even for $3\times 3$ matrices: at length 22 over $\F$ there are $2^{594}$ choices of entries.

\subsection{Wang's Table}\label{sec:wang}

Wang's method bounds $R_{\F}(\mm)$ by bounding the ranks of easier problems, in which the input $A$ must meet some conditions \cite{wang2026automated}.
A \emph{condition} is a nonzero vector $x\in\F^9$, and $A$ meets it when $\sum_i x_iA_i=0$.
For a set of conditions, the rank of the \emph{restricted problem} is the fewest products a bilinear algorithm needs to compute $AB$ for every $A$ that meets all of the conditions and every $B$.

A set of conditions spans a subspace $S$ of $\F^9$, and $A$ meets every condition in the set exactly when it meets every condition in $S$; we then say that $A$ \emph{meets} $S$ \cite{wang2026automated}.
So two sets that span the same $S$ give the same restricted problem, and we write $R(S)$ for its rank.
$S=\{0\}$ imposes nothing, so $R(\{0\})=R_{\F}(\mm)$.
If $S\subseteq S'$ then $R(S')\le R(S)$, because an algorithm that is correct for every $A$ that meets $S$ is also correct for every $A$ that meets $S'$ \cite{wang2026automated}.

A lower bound on $R(S)$ limits how many columns of $U$ a decomposition of $T$ can have in $S$.
A column $u$ of $U$ is a vector of $\F^9$, and its product multiplies $\sum_i u_iA_i$ by a combination of entries of $B$.
If $u$ lies in $S$, then $\sum_i u_iA_i=0$ for every $A$ that meets $S$, and the product is 0.
The other products still compute $AB$ for every $A$ that meets $S$, so they are an algorithm for the restricted problem, and there are at least $R(S)$ of them.
So a decomposition of $T$ of length $r$ has at most $r-R(S)$ columns of $U$ in $S$ \cite{wang2026automated}.

Multiplying $A$ by invertible matrices on either side, or transposing it, does not change $R(S)$ \cite{degroote1978varieties,burichenko2016isotropy}.
For $3\times 3$, after symmetry, there are 496 classes of subspaces.
We arrange them in rows by $\dim S$, the number of independent conditions, from row~9 ($S=\F^9$, which allows only $A=0$) to row~0 (matrix multiplication itself).
Wang bounded the rank of every class and derived $R_{\F}(\mm)\ge 20$ \cite{wang2026automated}.

%% file: sections/symmetry.tex
\section{Symmetry Breaking}\label{sec:symmetry}

In 1978, de Groote classified every linear transformation that maps the matrix multiplication tensor to itself \cite{degroote1978varieties}.
Each such transformation is a symmetry that turns a decomposition into another decomposition of the same length. 
Every symmetry is a combination of column permutations, sign flips, sandwiches, cyclic maps, and transpose maps \cite{degroote1978varieties,burichenko2016isotropy}.
Sign flips, which negate two of the three columns of one product, do nothing over $\F$, and we fully break column permutations, the cyclic maps, and the transpose maps.
For sandwiches, we propose a novel method of symmetry breaking; we apply it only to the sandwiches that keep weight invariant, but the method itself does not need weight to be invariant.
This work was inspired by the work of Deza et al.\ \cite{deza2023fast} and Heule et al.\ \cite{heule2021new}.

Fix a shape $\langle n,m,p\rangle$: $A$ is $n\times m$, $B$ is $m\times p$ and $C=AB$ is $n\times p$.
A decomposition $(U,V,W)$ of length $r$ has columns $u_\ell$, $v_\ell$ and $w_\ell$, which we read as $n\times m$, $m\times p$ and $n\times p$ matrices.
Lower bounds over $\F$ transfer to lower bounds over $\Z$ \cite{hopcroft1969minimizing,hopcroft1973duality,amitsur1950minimal}, so we work over $\F$ and view the symmetries through their action there.

\subsection{Column Permutation}
The decomposition is a sum over its $r$ products, so applying a permutation $\pi$ to the columns of $U$, $V$ and $W$ gives an equivalent decomposition.
Over $\F$, this is unchanged.
Deza et al.\ break this symmetry with a lexicographic constraint between consecutive columns, stated over the individual coefficients of $U$ and $V$ \cite{deza2023fast}.
We use the same idea, but our solver is implemented as a depth-first search in which each decision fixes an entire column $(w_\ell,u_\ell,v_\ell)$.
Over $\F$ a column is a string of $np+nm+mp$ bits, which is 27 bits at $\langle 3,3,3\rangle$, so each decision chooses among $2^{27}$ values, and a decomposition takes $r$ decisions.
We order columns lexicographically by requiring that the value of the bitstring encoding each column is $\le$ the previous one.
Thus, the search can produce exactly one column order for every decomposition.

\subsection{Sandwiches (Change of Basis)}
Each column of $U$ $V$ and $W$ is a flattened matrix.
Read row by row, a column of $U$ is an $n\times m$ matrix $u$, a column of $V$ is an $m\times p$ matrix $v$, and a column of $W$ is an $n\times p$ matrix $w$.
Fix invertible matrices $X$, $Y$ and $Z$ of sizes $n\times n$, $m\times m$ and $p\times p$.
The following map rewrites the decomposition in a new basis; it rests on the identity $AB=X^{-1}(XAY^{-1})(YBZ^{-1})Z$, so it does not change the product:
\[ u\mapsto XuY^{-1},\qquad v\mapsto YvZ^{-1},\qquad w\mapsto (X^{-1})^{\top}wZ^{\top}, \]
and if the input is a valid decomposition, the result is a valid decomposition.

Over $\F$, every invertible $X$, $Y$ and $Z$ give a symmetry that keeps validity, but our solver implementation only leverages the permutation matrices. Recall that the weight of a decomposition (the number of nonzeros) corresponds to the number of additions used by the equivalent algorithm.
Our solver minimizes the weight by filtering provably suboptimal solutions during the search; this is inspired by the sparsity constraints used by Deza et al.\ \cite{deza2023fast}.

\begin{theorem}\label{thm:weight_sandwich}
Over $\F$, let $X$, $Y$ and $Z$ be invertible.
(1) Their sandwich keeps the weight of every decomposition if and only if (2) $X$, $Y$ and $Z$ are permutation matrices.
\end{theorem}

\begin{proof}
\textbf{(2)$\Rightarrow$(1)}: Permutation matrices only reorder the rows and columns of $u$, $v$ and $w$, so every column keeps its weight.
\textbf{(1)$\Rightarrow$(2)}: Apply the sandwich to the decomposition of the naive algorithm, which has one product $A_{ij}B_{jk}$ for each $i$, $j$ and $k$.
Product $A_{ij}B_{jk}$ has $u=e_ie_j^{\top}$, $v=e_je_k^{\top}$ and $w=e_ie_k^{\top}$, where $e_i$ is the $i$-th unit vector, so each of the $3nmp$ factors has a single 1.
The sandwich is invertible, so no factor becomes 0, and the weight stays $3nmp$ only if every factor still has a single 1.
The new $u$ is $(Xe_i)(e_j^{\top}Y^{-1})$, column $i$ of $X$ times row $j$ of $Y^{-1}$, so its number of 1s is the product of theirs.
Hence every column of $X$ and every row of $Y^{-1}$ has a single 1, which makes $X$ and $Y$ permutation matrices.
Likewise, the new $v$ is $(Ye_j)(e_k^{\top}Z^{-1})$, so $Z$ is a permutation matrix.
\end{proof}

There are $(3!)^3=216$ permutation sandwiches for $\langle 3,3,3\rangle$.
The full group of sandwiches has $168^3=4{,}741{,}632$ elements, since 168 of the $3\times 3$ matrices over $\F$ are invertible, so $4{,}741{,}416$ are symmetries not broken by the solver.

\subsubsection{Breaking the Permutation Sandwiches Efficiently}
Let $G$ be the set of the $n!\,m!\,p!$ permutation sandwiches (216 at $\langle 3,3,3\rangle$).
The search stores a \emph{prefix}, a partial decomposition, as a list $e=(e_1,\dots,e_k)$ of $k$ columns in non-increasing order.
For $g\in G$ and a column $x$, we call $g(x)$ an \emph{image} of $x$, and the set of all images of $x$ its \emph{orbit}.
Let $g(e)$ apply $g$ to every column of $e$, and let $\sortdesc(g(e))$ sort the result back into non-increasing order.
Two lists of the same length are compared bit by bit, and the first position where they differ decides.
The \emph{class} of $e$ is the set of decompositions obtained from $e$ by a sandwich in $G$ and a reordering of columns, each written as a non-increasing list; this set is exactly $\{\sortdesc(g(e)) : g\in G\}$.
We call $e$ \emph{beaten} if $\sortdesc(g(e))>e$ for some $g\in G$, and the solver discards any list that can be beaten.
A class is finite, so it contains exactly one unbeaten list: its greatest member.
The search builds the list one column at a time, so it must decide on prefixes.

\begin{theorem}\label{thm:beaten_prefix}
If a prefix $p$ is beaten, then every non-increasing list that starts with $p$ is also beaten.
\end{theorem}

\begin{proof}
Let $\sortdesc(g(p))>p$, and let $e$ start with $p$.
Since $g(e)$ contains $g(p)$, and the $i$-th largest entry of a list is at least the $i$-th largest entry of any part of it, the first $|p|$ entries of $\sortdesc(g(e))$ are each at least those of $\sortdesc(g(p))>p$, while $e$ agrees with $p$ there; hence $\sortdesc(g(e))>e$.
\end{proof}

So the search can discard a prefix as soon as it is beaten without losing the greatest member of any class.
Applying all of $G$ at every node would be slow, so when a new column is added, the solver only tests what that column can change; we call this procedure, described below, the \emph{incremental test}.

Let $e$ be an unbeaten prefix, $c\le e_k$ the candidate column, and $(e,c)=(e_1,\dots,e_k,c)$ the prefix extended by $c$.
For $g\in G$, the list $\sortdesc(g(e,c))$ overtakes $(e,c)$ at position $q$ when its first $q-1$ entries equal $e_1,\dots,e_{q-1}$ and its next entry is larger than the next entry of $(e,c)$.

When $q=1$, some image must exceed $e_1$.
Since $e$ is unbeaten, no image of $e_1,\dots,e_k$ exceeds $e_1$, so the question is whether some image of $c$ does.
A column's value is its bit string with $w$ first, and the $w$ part of $g(c)$ is $XwZ^{-1}$, which does not depend on $u$ or $v$.
So a precomputed table with the greatest $XwZ^{-1}$ for each of the $2^{np}$ possible $w$ matrices settles the question, unless that greatest value equals the $w$ part of $e_1$.
In that case, the solver tries only the sandwiches whose $XwZ^{-1}$ equals the $w$ part of $e_1$, and compares their $XuY^{-1}$ with the $u$ part of $e_1$, then their $YvZ^{-1}$ with its $v$ part.

When $q>1$, there are two cases: either $g$ maps each of $e_1,\dots,e_{q-1}$ to itself, or it does not.

\emph{Case 1: $g(e_m)=e_m$ for every $m<q$.}
For such a $g$, no image of $e_q,\dots,e_k$ exceeds $e_q$, since otherwise $e$ would be beaten, so $g$ overtakes $(e,c)$ at position $q$ exactly when $g(c)>e_q$, a single comparison of two columns.

Let $S_j$ be the set of sandwiches that fix each of $e_1,\dots,e_j$; the test at position $q$ walks $S_{q-1}$ and compares each $g(c)$ with $e_q$.
When $e_{j+1}$ is placed, $S_{j+1}$ is the members of $S_j$ that fix $e_{j+1}$, so the sets only shrink, and once $S_j$ holds only the identity, positions after $j$ no longer need to be tested for this case.

\emph{Case 2: $g(e_m)\neq e_m$ for some $m<q$.}
Let $t<q$ be the first position with $g(e_t)\neq e_t$, and let $y$ be a column of $(e,c)$ whose image fills position $t$, so $g(y)=e_t$.
Then $y$ is not $e_t$, and not one of $e_1,\dots,e_{t-1}$, whose images are themselves, so $y$ comes after position $t$ in $(e,c)$: a column placed after $e_t$, or the candidate $c$.
The columns $y$ and $e_t$ are in the same orbit, and we call two such columns \emph{twins}; so every $g$ in Case 2 fixes $e_1,\dots,e_{t-1}$ and maps a later twin of $e_t$ onto $e_t$.

The solver keeps a list of every sandwich that, for some $t$, fixes $e_1,\dots,e_{t-1}$ and maps a later twin of $e_t$ onto $e_t$.
When $y$ is placed, for each earlier twin $e_t$ of $y$ it adds every $g$ with $g(y)=e_t$ that fixes $e_1,\dots,e_{t-1}$; these are found directly from $y$ and $e_t$, without a pass over $G$, and are removed when the search backtracks past $y$.
To test $c$, the solver adds its entries in the same way, and for every $g$ in the list compares the whole list $\sortdesc(g(e,c))$ with $(e,c)$.

To find twins quickly, the solver gives each column $(w,u,v)$ a key that is the same for every column in its orbit.
A sandwich only permutes the rows and columns of $w$, so the greatest matrix, as a bit string, that such permutations of $w$ can reach, is the same for $w$ and for its image; the same holds for $u$ and $v$.
The key is the triple of these greatest matrices, each read from a precomputed table, so columns with different keys are never twins, and $c$ is only compared with placed columns that share its key.

Let $e$ be a prefix built by the search from a first column $e_1$ that is the greatest in its orbit.
By induction on $k$, $e$ is unbeaten, so the arguments above for $q=1$, Case 1 and Case 2 apply: for every candidate $c\le e_k$, the incremental test rejects $c$ if and only if $(e,c)$ is beaten.

\subsection{Cyclic and Transpose}
The last two symmetries change the roles of $u$, $v$ and $w$, and are applied to every column:
\[ \tau\colon(u,v,w)\mapsto(v^{\top},u^{\top},w^{\top}),\qquad \rho\colon(u,v,w)\mapsto(v,w^{\top},u^{\top}). \]
The \emph{transpose} $\tau$ comes from $(AB)^{\top}=B^{\top}A^{\top}$ and turns a decomposition for $\langle n,m,p\rangle$ into one for $\langle p,m,n\rangle$, and the \emph{cyclic map} $\rho$ turns it into one for $\langle m,p,n\rangle$.

Both maps only move and transpose entries, so they keep the validity and weight of every decomposition.
Combining them gives six maps.
A map is a symmetry of one problem only when it keeps the shape: $\tau$ needs $n=p$, and $\rho$ needs $n=m=p$; let $H$ be the maps among the six that keep $\langle n,m,p\rangle$.

The solver breaks these maps together with the sandwiches.
Let $G$ now be the set of maps that apply a map of $H$ and then a permutation sandwich, so $|G|=|H|\,n!\,m!\,p!$, which is $6\cdot 216=1{,}296$ at $\langle 3,3,3\rangle$.
Composing two maps of $G$ gives a map of $G$, so the definitions and arguments for breaking sandwiches hold for this larger $G$, including Theorem~\ref{thm:beaten_prefix} and the incremental test.

So the solver runs the same incremental test, and its sets $S_j$ and its list of twins simply hold maps of the larger $G$.
Every image of a column $x$ under $G$ is a sandwich image of $h(x)$ for some $h\in H$, so the solver asks the two lookup tables about each $h(x)$ and takes the greatest answer.

\subsection{The Solver Itself}

The solver is available on Zenodo \cite{RR26solver}.
It is written in Julia, and we copied it line for line into Lean, where we prove the results of this section: running the solver produces exactly one representative of each class.
Together, the column order, the sandwiches and the cyclic and transpose maps shrink the search by a factor of up to $r!\cdot 1{,}296$, which is about $1.58\times 10^{20}$ at $r=19$.
We ran the solver to completion at $r=19$ and found no solutions, which proves $R_{\F}(\mm)\ge 20$, a bound that Wang had already proved with his table \cite{wang2026automated}.
His table gives lower bounds for its classes, not their exact values, and we expected that using AI to combine our symmetry breaking with his table would let us find $R_{\F}(\mm)$.

%% file: sections/compression.tex
\section{Generating Compact Proofs}\label{sec:compression}

\subsection{Recursive Compression}\label{subsec:recursive}

Our goal was to generate a Lean proof for each class of Wang's table; the cost of that proof is the time Lean takes to check it.
AI agents worked on the classes row by row, starting from the most constrained row, row~9, and working up to row~0, which is $R_{\F}(\mm)$ itself.

We directed the agents to treat proof generation as a constraint programming problem.
Each agent analyzed its class, took measurements, and combined our symmetry-breaking techniques with constraints designed for that class until the class could be solved quickly.
An agent kept working until it had a computational proof that could be turned into a Lean proof that checks in under an hour.

To reuse what worked, we generalized the successful constraints and kept them in two collections.
The first holds tools for generating computational proofs.
It grew into a mix of techniques from many areas of mathematics, so we designed a \emph{recursive compression loop} that unifies them, and the agents built it.

Each new class is attacked with a brute-force search tree, but at each layer every technique in the collection is tried on every branch, to see whether the branch closes.
The loop then recurses on the surviving branches, until the class is closed or its time runs out.
A class that resists the loop gets a dedicated agent, which works on new techniques to close the remaining branches.
A class the loop closes gets a map for its Lean proof: which technique closed which branch.

The second collection holds tools for turning computational proofs into Lean proofs and for compressing those Lean proofs.
Every tool in it is tried on the map, and if the resulting Lean proof takes more than an hour to check, an agent is assigned to invent new techniques for that proof.
Each new technique that works is then considered for both collections.

\subsection{Pushing Up}\label{subsec:pushup}

Sometimes the agents ran out of good ideas for a class, and the loop stalled.
If the bound of a class is true, no node of its search tree leads to a decomposition, so a complete set of constraints closes every node.
We sample random nodes at the second-to-last layer of the tree and measure how many of them the existing constraints close; the nodes left open are the target.
The agents study these nodes, invent constraints that close them, and sample again, repeating until 100\% of the sampled nodes are closed.
Then the same is done one layer up, so the layer at which every node is closed moves up the tree, which gives the method its name.Constraints found this way join the two collections like any other, so the final proof covers every node, not only the sampled ones.

\subsection{Result}

The result is a Lean proof that $R_{\F}(\mm)\ge 22$ and $R_{\Z}(\mm)\ge 22$ \cite{RR26}, archived on Zenodo \cite{RR26lean}.
Its last step leverages the rank-sum lemma from Yang et al.\ \cite{Yan26}.
All 496 classes have a lower and an upper bound in Lean, and for 359 the two are equal, up from 195 for Wang \cite{Wan26b}.
Our lower bounds exceed Wang's for 252 classes, by one for 245 and by two for 7.
The upper bounds come from our own decompositions, except for row~0, whose bound of 23 is Laderman's \cite{laderman1976noncommutative}.
Table~\ref{tab:results} in Section~\ref{sec:t23} gives the bounds by row.

%% file: sections/tomar.tex
\providecommand{\F}{\mathbb{F}_2}
\providecommand{\Z}{\mathbb{Z}}
\providecommand{\mm}{\langle 3,3,3\rangle}
\providecommand{\lb}{\operatorname{lb}}
\providecommand{\cp}{\operatorname{cap}}
\providecommand{\CHECK}[1]{\textbf{[CHECK: #1]}}

\section{Raising the Lower Bound to 23}\label{sec:t23}
Under our direction, AI agents proposed the ingredients of the proof, implemented them and proved them.
Our part was to pose the problem, to set the criterion for a finished result, to organize the agents, and to judge when their results could be trusted.
The mathematics of the proof is written out in a companion paper \cite{Tom26}, so while this section provides an overview of the proof, it focuses on the human role in the process.

Like the bound of 22, the proof starts from the limits that Wang's table puts on the columns of $U$ in each subspace (Section~\ref{sec:wang}) \cite{DAm26,Wan26b,Yan26}; at length 22 these limits alone do not exclude every decomposition, so the proof adds constraints and two searches.
The proof raises the lower bounds described in Section \ref{sec:compression} for $111$ more of the $496$ classes (Table~\ref{tab:results}) \cite[Sect.~3]{Tom26}.
\input{sections/results_table}

Each column of $U$, read as a $3\times 3$ matrix, has rank 1, 2 or 3, and the rank-sum lemma from Yang et al.\ states that these ranks sum to at least 27 \cite{Yan26}.
For a decomposition of length 22, let $n_q$ be the number of columns of $U$ of rank $q$.
The lemma rules out $(n_1,n_2,n_3)=(22,0,0)$, whose ranks sum to 22, but allows $(17,5,0)$, whose ranks sum to 27.
Our work strengthened the lemma to a condition on every pair of terms, which rules out eight triples that the lemma allows, including $(17,5,0)$ \cite[Sect.~4]{Tom26}.
Our work also produced other similar constraints for filtering the searches, by bounding the number of columns of $U$ in certain subspaces \cite[Lemma~9.1 and Theorem~9.2]{Tom26}.

With these constraints, an exhaustive search lists, up to symmetry, every set of 22 matrices that could be the columns of $U$ in a valid decomposition of length 22. 
Then a second search shows that no $V$ and $W$ combine with these sets to form a valid decomposition.
Together with Laderman's algorithm this gives $R_{\F}(\mm)=23$, and thus $R_{\Z}(\mm)=23$.

\subsection{Posing the problem}\label{subsec:t-pose}

We gave the problem to the agents as two searches.
The raised bounds imply that no two columns of $U$ are equal, so the columns of $U$ at length 22 form a set of 22 nonzero matrices.
The first search is a constraint satisfaction problem: choose 22 of the 511 nonzero $3\times 3$ matrices over $\F$.
Each subspace $S$ gives one constraint: if $\ell$ is the table's lower bound on $R(S)$, at most $22-\ell$ of the chosen matrices lie in $S$.
Many of these constraints follow from others, and the search uses the about 3.8 million that do not.
The symmetries of $T$ act on the sets of 22 matrices as a group of order $56{,}448$.
To list only one set from each orbit, the search uses orderly generation \cite{Rea78,McK98}, following the design of Wang's profile enumerator \cite{Wan26b}.
The second search takes a set that survives and decides exactly whether some $V$ and $W$ complete it to a decomposition.
It assigns the terms one at a time and, after each, propagates rank conditions on the part of $T$ that the remaining terms must produce, adapting restriction lemmas from \cite{DAm26,Wan26b}.

This form gave the agents two kinds of tasks, each with a plain measure of success.
New constraints were judged by how much they shrank the first search, and changes to the refutation by how much they shortened the second.
A new constraint was admitted only if it was a statement about every decomposition of length $22$, with a checkable proof.
We split the search by the number $k$ of columns of $U$ of rank one into the cases (I) $k\le 12$, (I$'$) $k=13$ and (II) $k\ge 14$.
In cases (I) and (I$'$) matrices are added in order of decreasing rank, which keeps their search trees small.
Case (II) is far larger than cases (I) and (I$'$).

Our goal was to encode the theorem in Lean~4 \cite{dMU21} with Mathlib \cite{mC20}, checked by the kernel, and depending only on the axioms \texttt{propext}, \texttt{Classical.choice} and \texttt{Quot.sound}.
We build on the Lean proof of Section~\ref{sec:compression}, which does not stop at rank.
That proof encodes the standard fact, going back to Strassen \cite{strassen1969gaussian}, that a lower bound on rank limits the number of multiplications of every $3\times 3$ algorithm that can be applied recursively.
The rank statement is the following, and \cite{RR26} explains how it reduces to a statement about algorithms.

\begin{theorem}[\texttt{R22K.Final.rank\_ge\_23}]\label{thm:t-final}
Let $U$, $V$ and $W$ be $9\times n$ matrices over $\F$ that form a decomposition of $T$ (Section~\ref{sec:decompositions}).
Then $n\ge 23$.
\end{theorem}
The definitions are the elementary ones, written out in a short file.
A reader must check the statement and these definitions, as we did; the kernel checks everything else.
Because agents wrote most of the code, every search was required to emit certificates for Lean to check.
We also set budgets, requiring the kernel check to take less than one million vCPU-hours and approving the full build only when a cost model estimated that a minimal run would stay within a fixed budget.

\subsection{Organizing the agents}\label{subsec:t-org}

The agents worked through a shell on a development machine and could start cloud machines on their own, within spending limits that we set.
Each part of the proof (such as one enumeration, or the search at length $22$) had a producer agent.
It wrote the generator and any checker needed for the part's certificates, then published one theorem for the part.
The other agents were a coordinating agent that kept the plan, reported to us and carried out our decisions, an integrating agent for the final theorem, an infrastructure agent for the build pipeline and machines, and agents that reviewed the paper's claims against the Lean development and the run records.

The final theorem was first written as a skeleton whose hypotheses were the missing parts.
Each hypothesis was assigned to one agent, and its statement was fixed in advance.
A producer had finished its part when it published a theorem with that statement.
The final module checks that each hypothesis is, up to definitional equality, the statement its producer published.
Agents could then work in parallel, agreeing only on the statements of the hypotheses.

Many proposed ideas did not pay off, and cheap measurements showed this before much work went into them, as in the following cases.
A census of the capacity constraints that were tight at the search nodes showed that the lower bounds of their classes were already exact, and that raising further entries of the table could remove at most about $5\%$ of the nodes in the hardest part of case (II), and this line was therefore dropped.
In the first search the states of dead nodes never repeated exactly, so a nogood cache could not help and none was built.
For case (II), several possible bounds were considered, each limiting the number of columns of $U$ in every subspace of one orbit.
The nodes of the enumerations that would prove them were counted exactly before the build, and the bounds to be proved were chosen so that the kernel could check them within the budget.
The two enumerations used have about $6.1\cdot 10^{10}$ and $1.3\cdot 10^{10}$ nodes.
Ideas that failed were written down with their measurements, so that later agents would not try them again.

\subsection{Making every step checkable}\label{subsec:t-check}

The certificates required in Section~\ref{subsec:t-pose} follow earlier computer proofs that check a large computation with a checker proved sound, such as the formal proof of the four colour theorem \cite{Gon08}.
For each kind of certificate the Lean development defines a checker, a function with Boolean values, and proves that it is sound: if it returns \texttt{true} on some data, the statement that the data certify holds.
The kernel evaluates every check, so a wrong or missing certificate makes a check or a covering proof fail, whether the fault lies in a search program, in a generator that turns the search output into Lean modules or in the scheduler.
The only such failure came from a parser bug in an early version of one generator, whose packages the kernel rejected ($149$ build attempts on $41$ packages).

The certificates are grouped into Lean modules, and the modules into packages (Table~\ref{tab:t-scale}).
A module keeps its certificates as private declarations and exports one statement about the part of the search it covers.
Aggregating modules prove in the kernel that the parts cover all searches and enumerations.
When a module is built, an audit program traverses its proofs, independently of Lean's own table of axioms, and records its axioms and obligations to other modules.

Before the release, a final check confirmed that every dependency was present and every package had passed its audit.
The axioms of the final theorem were read in two independent ways, with \texttt{\#print axioms} and as the union of the axioms recorded at build time.
A scan of all modules found no \texttt{sorryAx} and no axiom that trusts compiled code.

The search programs were optimized many times, and each new version was compared with the previous one on a fixed benchmark of jobs.
A new version was accepted only if it produced the same candidates, or exactly those that a new constraint allows, and a change made only for speed also had to reproduce the node and leaf counts.
The distributed search was required to give the same results as a single process, even when a host was lost or a process was killed.
These identity tests found two bugs, one of which the audits could not have caught.

Table~\ref{tab:t-checks} gives the scope and outcome of the checks below.
The decompositions of length $23$ in Kauers' collection \cite{Kau,KM22} were checked against the constraints, with the lower bounds used in the proof.
The completion search was run on feasible inputs, taken from a known decomposition of length $23$.

\begin{table}[!ht]
\caption{Checks beyond the kernel check of every module, of the constraints and the completion search (top) and of the build (bottom).}\label{tab:t-checks}
\centering\footnotesize
\begin{tabular}{@{}>{\raggedright\arraybackslash}p{3.0cm}>{\raggedright\arraybackslash}p{4.7cm}>{\raggedright\arraybackslash}p{4.0cm}@{}}
\toprule
\multicolumn{1}{@{}c}{Check} & \multicolumn{1}{c}{Scope} & \multicolumn{1}{c@{}}{Outcome}\\
\midrule
Known decompositions & $186{,}717$ cases from Kauers' collection, $8{,}283{,}458$ subspaces & no violation\\ \addlinespace
Completion search on feasible inputs & a decomposition of length $23$ and $12$ of its quotients & $13$ of $13$ completed\\
\midrule
Planted defects & five kinds, through the production build and audit & all rejected\\ \addlinespace
Replay by Lean's checker & seeded $0.1\%$ sample, $9{,}165$ private parts & $5{,}912$ replay, none fails\\ \addlinespace
Pre-registered regeneration & $24$ packages of the search at length $22$ & all export the original statement; $6$ byte for byte\\
\bottomrule
\end{tabular}
\end{table}

To confirm that they could fail, the build and the audit were tested with planted defects of the kinds they must catch, such as a public theorem resting on a private axiom or a private proof changed behind an unchanged public part.

Two independent re-checks replayed modules in the kernel outside the production build.
Lean's checker was run on a sample of the private parts of the final proof; many cannot be replayed, because they import a private part that was not kept.
The search at length $22$ is not in this sample, because its build deletes private parts earlier, so its packages were regenerated from the published inputs with all private parts kept.
The selection of packages, the procedure and the conditions for failure were written down before any regeneration ran.

{\sloppy The proof and the generators that regenerate its modules are archived on Zenodo \cite{Tom26lean}.\par}

\subsection{Running the computation}\label{subsec:t-run}

Table~\ref{tab:t-scale} gives the size of the build.
The CPU time of generating the certificates, which came on top of the build time shown there, was not recorded.
The total number of candidate sets in case (II) was not kept.

\begin{table}[!ht]
\caption{Size of the proof of the lower bound $23$.}\label{tab:t-scale}
\centering
\begin{tabular}{@{}lr@{}}
\toprule
Packages & about $151{,}000$\\
Lean modules & $14.2$ million\\
\quad of which for the search at length $22$ & about $5.0$ million\\
Elaboration and kernel checking & about $530{,}000$ vCPU-hours\\
\midrule
Candidate sets in case (I), all refuted & $3{,}580$\\
Candidate sets in case (I$'$), all refuted & $146{,}319$\\
Packages in cases (I), (I$'$) and (II) & $1$, $80$ and $18{,}110$\\
\quad subtrees covered in case (II) & $295{,}982$\\
\bottomrule
\end{tabular}
\end{table}

The build ran on preemptible cloud machines and took a little over a day.
Each finished piece of work was stored with its counts and hash, so that work lost with a machine could be recomputed and accepted only if both matched.


%% file: sections/results_table.tex
\makeatletter\edef\@currentlabel{\thesection}\makeatother\label{sec:table}
\begin{table}[!htb]
\centering
\scriptsize
\setlength{\tabcolsep}{2.5pt}
\begin{tabular}{c|c|>{\centering\arraybackslash}p{0.27\textwidth}|>{\centering\arraybackslash}p{0.25\textwidth}|cc|>{\centering\arraybackslash}p{0.19\textwidth}}
\hline
 & & & & \multicolumn{2}{c|}{exact} & \\
row & $n$ & \cite{Wan26b} & \cite{RR26} & \cite{Wan26b} & \cite{RR26} & raised by \cite{Tom26} \\
\hline
9 & 1 & 0 & 0 & 1 & 1 & \\ \hline
8 & 3 & 3, 6, 9 & 3, 6, 9 & 3 & 3 & \\ \hline
7 & 14 & 6$\times$2, 9$\times$6, 12$\times$5, 14 & 6$\times$2, 9$\times$6, 12$\times$5, 14 & 14 & 14 & \\ \hline
6 & 68 & 9$\times$6, 12$\times$26, 13, 14$\times$11, [14,15]$\times$3, 15$\times$18, [15,16], 16, [17,18] & 9$\times$6, 12$\times$26, 13, 14$\times$11, 15$\times$21, 16$\times$2, 18 & 63 & 68 & \\ \hline
5 & 162 & 11, 12$\times$10, [13,14]$\times$3, 14$\times$6, [14,15]$\times$13, 15$\times$60, [15,16]$\times$7, [15,17]$\times$8, 16$\times$5, [16,17]$\times$28, [16,18]$\times$15, [17,18]$\times$6 & 11, 12$\times$10, 14$\times$9, 15$\times$73, 16$\times$12, [16,17]$\times$5, [16,18], 17$\times$31, [17,18]$\times$18, 18$\times$2 & 82 & 138 & 16$\to$17 ($\times$5), 16$\to$18, 17$\to$18 ($\times$15) \\ \hline
4 & 162 & 14$\times$3, [14,15], 15$\times$14, [15,16], 16, [16,17]$\times$49, [16,18]$\times$9, 17$\times$4, [17,18]$\times$57, [17,19]$\times$20, [17,20]$\times$3 & 14$\times$3, 15$\times$15, 16$\times$2, [16,17]$\times$8, 17$\times$41, [17,18]$\times$31, [17,19], [17,20], 18$\times$39, [18,19]$\times$17, [18,20]$\times$4 & 22 & 100 & 16$\to$17 ($\times$8), 17$\to$18 ($\times$23), 18$\to$19 ($\times$19) \\ \hline
3 & 68 & 15, [16,17]$\times$3, 17$\times$4, [17,18]$\times$13, [17,19]$\times$4, 18$\times$4, [18,19]$\times$16, [18,20]$\times$20, [18,21]$\times$3 & 15, 17$\times$7, 18$\times$16, [18,19]$\times$18, [18,21], 19$\times$2, [19,20]$\times$19, [19,21]$\times$4 & 9 & 26 & 18$\to$19 ($\times$17), 19$\to$20 ($\times$18) \\ \hline
2 & 14 & 18, [18,19]$\times$4, [18,20], [19,20]$\times$3, [19,21]$\times$5 & 18, 19$\times$4, [19,20], 20$\times$2, [20,21]$\times$6 & 1 & 7 & 19$\to$20, 20$\to$21 ($\times$3) \\ \hline
1 & 3 & [19,21]$\times$3 & [20,21], 21$\times$2 & 0 & 2 & 20$\to$21 \\ \hline
0 & 1 & [21,23] & [22,23] & 0 & 0 & 22$\to$23 \\ \hline
total & 496 & & & 195 & 359 & 112 \\
\hline
\end{tabular}
\caption{Wang's table by row, where row $d$ holds the classes with $\dim S=d$ and $n$ is the number of classes in the row.
A class is shown as its value when it is known exactly, or as an interval [lower bound, upper bound] otherwise, followed by its multiplicity ($\times$).
The columns give the bounds of Wang \cite{Wan26b} and of Section~\ref{sec:compression} \cite{RR26}, the number of classes known exactly with each, and the lower bounds that Section~\ref{sec:t23} raises \cite{Tom26}.}
\label{tab:results}
\end{table}

%% file: sections/weight.tex
\section{Optimal Weight}\label{sec:weight}
Lean verification of all the results in this section is available on Zenodo \cite{Tom26weight}, unless otherwise stated.
The fewest nonzero coefficients of a decomposition with 23 products is 139, over $\F$ and over $\Z$.
Over $\F$ there are exactly 648 decompositions of weight 139, each counted as a set of 23 products.
All of them are images of Smirnov's decomposition \cite{smirnov2013bilinear} under the 1,296 symmetries that keep weight (Section~\ref{sec:symmetry}), so after symmetry the optimum over $\F$ is unique.
Every decomposition of weight 139 over $\F$ can be lifted to a decomposition over $\Z$ with coefficients in $\{-1,0,1\}$, and every decomposition of weight 139 over $\Z$ has all its coefficients in $\{-1,0,1\}$.
After symmetry, there are exactly 4 decompositions of weight 139 over $\Z$.
If every sum is computed directly, a decomposition with weight $w$ uses $w-55$ additions: a sum of $k$ terms takes $k-1$ additions, and there are $23+23+9=55$ sums.
So every algorithm with 23 products that computes each sum directly uses at least 84 additions.

The count can be lowered by using repeated sums \cite{martensson2024beast}.
Additions are used to combine the entries of $A$, to combine the entries of $B$, and to form $C$ from the products; each of the three is a separate program, each step adds or subtracts two earlier values, and every repeated sum is computed once.
Each column of $U$ gives the combination of entries of $A$ that one product needs, as in Figure~\ref{fig:strassen_uvw}.
Let $\ell(U)$ be the fewest additions that compute all of these combinations, and define $\ell(V)$ and $\ell(W)$ in the same way from the columns of $V$ and $W$.
The sums of entries of $A$ take at least $\ell(U)$ additions and the sums of entries of $B$ at least $\ell(V)$.
Forming $C$ runs the other way, from 23 products to 9 entries, and by the transposition principle it takes at least $\ell(W)+23-9=\ell(W)+14$ additions.
In total, that is at least $\ell(U)+\ell(V)+\ell(W)+14$ additions.

The cyclic map from Section~\ref{sec:symmetry} rotates $U$, $V$ and $W$ and maps decompositions to decompositions, so proving $\ell(U)\ge 12$ for every decomposition proves the same for $V$ and $W$.
Such a proof implies that every algorithm with 23 products over $\F$ or $\Z$ uses at least $3\cdot 12+14=50$ additions.
An exhaustive search over programs with at most 11 additions finds 13,898 candidates for $U$ that pass necessary conditions.
None of them extends to a decomposition with 23 products.
The step from $\ell\ge 12$ to 50 is formalized in Lean; the bound $\ell\ge 12$ is checked by computer, and was reviewed independently, but is not formalized.
The bound does not cover algorithms that add entries of $A$ to entries of $B$, or algorithms that first change the basis of the input and output matrices.

The best known algorithm uses 55 additions, reached by Karunaratne and Idamekorala \cite{karunaratne2026additions} and by Sidebottom \cite{sidebottom2026additions} on different decompositions, so with reuse the minimum is between 50 and 55.

%% file: sections/conclusion.tex
\section{Conclusion}\label{sec:conclusion}

We proved in Lean that $R_{\F}(\mm)=R_{\Z}(\mm)=23$, so Laderman's algorithm is optimal, and that the minimum weight of a decomposition of length 23 is 139, so Smirnov's decomposition \cite{smirnov2013bilinear} has optimal weight.
When this project began, the problem was considered intractable, and the lower bound had not moved since 2003.
Wang's table was the breakthrough that made the problem tractable: it divides one intractable search into 496 smaller problems, whose bounds combine into a bound on the rank \cite{wang2026automated}.
Moving the lower bound up to 23 required putting together our symmetry-breaking solver, his table, and strategies for directing AI agents to design constraints and compact Lean proofs.
With more resources, we expect these techniques to yield optimal decompositions for $4\times 4$ matrices and beyond.
They may be especially effective when combined with the new techniques behind the recent proof that the exponent of matrix multiplication is at most $9/4$ \cite{openai2026ninefourths}.